\documentclass[aps,prl,reprint,superscriptaddress,longbibliography,nofootinbib,floatfix,raggedbottom]{revtex4-2}
\usepackage[T1]{fontenc}
\usepackage[utf8]{inputenc}
\usepackage{lmodern,microtype,amsmath,amssymb,amsthm,mathtools,bm}
\usepackage{graphicx,booktabs,array,longtable}
\usepackage[dvipsnames]{xcolor}
\usepackage{tikz,pgfplots}
\pgfplotsset{compat=1.17}
\usetikzlibrary{arrows.meta,positioning,calc}
\usepackage{hyperref}
\hypersetup{colorlinks=true,linkcolor=MidnightBlue,citecolor=MidnightBlue,urlcolor=MidnightBlue,pdftitle={Smoothing the Page Curve of Reflected Entropy},pdfauthor={Pratik Rath},pdfsubject={Reflected entropy at an entanglement wedge disconnection}}
\DeclareMathOperator{\Tr}{Tr}
\DeclareMathOperator{\Var}{Var}

\DeclareMathOperator{\rank}{rank}
\newcommand{\E}{\mathbb E}

\newcommand{\Eqref}[1]{Eq.~\eqref{#1}}
\newcommand{\secref}[1]{Sec.~\ref{#1}}
\newcommand{\figref}[1]{Fig.~\ref{#1}}
\newcommand{\1}{\mathbf 1}

\newcommand{\formulaspace}{\unskip\nobreak\hskip 0pt plus 4em\penalty 100\hskip 0pt plus -4em\space}
\begin{document}
\title{Smoothing the Page Curve of Reflected Entropy}
\author{Pratik Rath}
\affiliation{Department of Theoretical Physics, Tata Institute of Fundamental Research, Homi Bhabha Rd, Mumbai 400005, India}
\affiliation{Department of Physics, Indian Institute of Technology Bombay, Powai, Mumbai 400076, India}
\begin{abstract}
The classical holographic prescription for reflected entropy jumps when the entanglement wedge disconnects. For semiclassical coherent states, we propose $S_R=2p_c\,EW_c$ at leading order, with $p_c$ the probability that the minimal surface bounds a connected wedge and $EW_c$ its cross-section in Planck units. An $O(\sqrt G)$ spread in the area gap smooths the jump and suppresses sectors that are leading for fixed-area states. We derive the formula in a two-tensor model of a four-boundary AdS$_3$ wormhole with Gaussian heavy OPE coefficients and predict the transition profile for two vacuum intervals in holographic CFT$_2$.
\end{abstract}
\maketitle
\setcounter{secnumdepth}{2}

\section{Introduction}
\label{sec:introduction}
In AdS/CFT, the entropy $S$ of a boundary region is given by the Ryu--Takayanagi (RT) formula: $S=\frac{A}{4G}$, the area of its minimal extremal surface in Planck units~\cite{RyuTakayanagi2006,HRT2007}. Two extremal surfaces exchange dominance at an entanglement phase transition, often going from a connected to a disconnected phase. Their areas agree at the transition, so $S$ is continuous but has a kink~\cite{Headrick2010}.

\begin{figure}[t]
\centering
\begin{tikzpicture}[x=1bp,y=1bp,line cap=round,line join=round]
\begin{scope}[x=.46bp,y=.46bp]
  \node[anchor=south west,inner sep=0pt,outer sep=0pt] at (0,0)
    {\includegraphics[scale=.46]{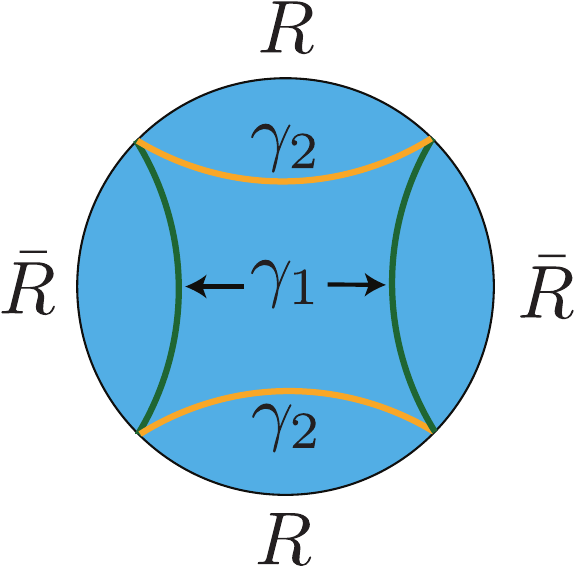}};
  \fill[white] (108,242) rectangle (167,271.64);
  \fill[white] (108,0) rectangle (167,30);
  \fill[white] (0,110) rectangle (30,159);
  \fill[white] (247,110) rectangle (276,159);
  \foreach \xx/\yy/\boundary in {137/257/A,137/13/B,14/135/{\bar R},262/135/{\bar R}}
    \node[font=\large,inner sep=0pt] at (\xx,\yy) {$\boundary$};
  \definecolor{diskfill}{cmyk}{.695313,.148438,0,0}
  \fill[diskfill] (87.6,119) rectangle (186.1,149.5);
  \begin{scope}[yshift=11.96bp]
    \clip (87.6,119) rectangle (186.1,149.5);
    \node[anchor=south west,inner sep=0pt,outer sep=0pt] at (0,0)
      {\includegraphics[scale=.46]{penington_rath_fig1.pdf}};
  \end{scope}
  \definecolor{crosssectionink}{HTML}{42265F}
  \draw[crosssectionink,line width=.95pt,dash pattern=on 2.5pt off 1.25pt]
    (85.82,133.9) -- (188.20,133.9);
  \fill[crosssectionink] (85.82,133.9) circle[radius=.8pt]
                         (188.20,133.9) circle[radius=.8pt];
  \node[text=crosssectionink,font=\large,anchor=north,inner sep=2pt] at (137,133.9)
    {$\Gamma_W$};
\end{scope}
\node[anchor=north west,inner sep=0pt,font=\footnotesize\bfseries] at (0,125) {(a)};
\node[anchor=north west,inner sep=0pt,font=\footnotesize\bfseries] at (136,125) {(b)};
\node[anchor=north west,inner sep=0pt,font=\footnotesize] at (152,125) {Gap distribution};
\definecolor{connectedcut}{cmyk}{.898438,.332031,.984375,.257813}
\definecolor{disconnectedcut}{cmyk}{0,.347656,.867188,0}
\begin{scope}[shift={(190,32)},x=15.8bp,y=153bp,font=\footnotesize,inner sep=1pt]
  \foreach \lo/\hi/\ink in {-3.25/0/disconnectedcut,0/3.25/connectedcut}{
    \fill[\ink!24!white] (\lo,0)
      -- plot[domain=\lo:\hi,samples=56] (\x,{exp(-0.5*\x*\x)/sqrt(2*pi)})
      -- (\hi,0) -- cycle;
    \draw[\ink!80!black,line width=.85pt]
      plot[domain=\lo:\hi,samples=56] (\x,{exp(-0.5*\x*\x)/sqrt(2*pi)});
  }
  \draw[black!65,line width=.45pt] (-3.32,0) -- (3.32,0);
  \draw[black!60,densely dashed,line width=.45pt] (0,0) -- (0,.411);
  \foreach \z in {-2,0,2}{
    \draw[black!65,line width=.45pt] (\z,0) -- (\z,-.014);
    \node[anchor=north] at (\z,-.018) {$\z$};
  }
  \node[text=disconnectedcut!55!black] at (-.84,.12) {$p_d$};
  \node[text=connectedcut!85!black] at (.84,.12) {$p_c$};
  \node[anchor=north] at (0,-.097) {$\Delta/s_\Delta$};
\end{scope}
\end{tikzpicture}
\caption{(a) The green and orange extremal surfaces for $R=A\cup B$ have areas $A_1$ and $A_2$, respectively. The dashed cross-section $\Gamma_W$ separates $A$ from $B$ when $A_1<A_2$. (b) A Gaussian gap $\Delta=A_2-A_1$ of standard deviation $s_\Delta$ at the crossing. The shaded halves give $p_d=p_c=1/2$.}
\label{fig:cut-conventions}
\end{figure}

To see how area fluctuations smooth this kink, expand the state in a basis of fixed-area states~\cite{DongHarlowMarolf2019,AkersRath2019,DongMarolf2020}. Let $A_1$ and $A_2$ be the areas of the extremal surfaces for the connected and disconnected wedges, respectively (see \figref{fig:cut-conventions}(a)). Neglecting bulk entropy, one finds~\cite{DongWang2020,MarolfWang2020,AkersPenington}
\begin{align}
 S&=\frac{\langle\min(A_1,A_2)\rangle_\psi}{4G}\\
   &=\frac{p_c\langle A_1\rangle_c+p_d\langle A_2\rangle_d}{4G},
 \label{eq:avg}
\end{align}
up to $O(\log(1/G))$ corrections~\cite{PeningtonRath2025}. Here\formulaspace $p_c=\Pr_\psi(A_1<A_2)$ and $p_d=1-p_c$. The averages in \Eqref{eq:avg} are the mean areas conditioned on $A_1<A_2$ and $A_2\leq A_1$, respectively. Near the transition, an $O(\sqrt G)$ spread in areas changes $S$ at $O(G^{-1/2})$~\cite{Srednicki,DongWang2020,MarolfWang2020}.\footnote{Related prescriptions affect the holographic R\'enyi entropy for $n<1$~\cite{DKRModified2024,PeningtonRath2025} and the entanglement negativity~\cite{DKRNegativity2025} at $O(G^{-1})$.}

In this paper we ask how the same fluctuations affect the reflected entropy. The canonical purification $|\sqrt{\rho_{AB}}\rangle$ is obtained by regarding the positive square root of $\rho_{AB}$ as a vector on the doubled Hilbert space $ABA^*B^*$. Reflected entropy is defined as its entanglement entropy across $AA^*:BB^*$, i.e., $S_R(A:B)=S(AA^*)$. The holographic prescription gives $S_R=2EW$~\cite{DuttaFaulkner2019}, with $EW=\operatorname{Area}(\Gamma_W)/(4G)$ for the minimal cross-section $\Gamma_W$ separating $A$ from $B$ in their entanglement wedge (see \figref{fig:cut-conventions}(a)). At a connected-to-disconnected transition, this cross-section can jump discontinuously from a finite geometric area to zero~\cite{TakayanagiUmemoto2017,NguyenEtAl2017,JokelaPonni2019,JainMahapatra2020,ChandrasekaranMiyajiRath2020,KusukiTamaoka2020,BabaeiVelniEtAl2020,AFLR2022RTN,AFLR2024III,BaoChuJiangMarch2026,BalasubramanianJiangRoss2026}. On the connected side, $S_R$ can exceed the mutual information $I(A:B)$ by $O(G^{-1})$, a signature of tripartite entanglement among $A$, $B$ and their purifier~\cite{AkersRath2020,HaydenParrikarSorce2021}.

We studied this transition in the PSSY model of black hole evaporation~\cite{PSSY2022,AFLR2022Page}, where the reflected spectrum splits into a connected and disconnected sector with weights $p_c$ and $p_d$ that contributes to $S_R$ by their classical answer giving
\begin{equation}\label{eq:conj}
S_R=2 p_c \,EW_c.
\end{equation}

However, calculations in random tensor networks~\cite{HaydenEtAl2016} revealed a further effect~\cite{AFLR2022II}. The fixed-area reflected spectrum includes sectors labeled by all integers $k\geq0$, each contributing $2k\,EW_c$ weighted by its probability. Near the transition, the $k\geq2$ sectors affect the leading entropy, complicating the simple picture of a connected and a disconnected sector.

In this paper, we propose that \Eqref{eq:conj} \emph{holds} for semiclassical coherent states. Area fluctuations suppress the higher sectors and modify the reflected entropy already at $O(G^{-1})$, compared with $O(G^{-1/2})$ for the entanglement entropy.

\section{The conjecture}
\label{sec:conjecture}
We consider a semiclassical coherent state $|\psi\rangle$ peaked on a single classical geometry, with two competing extremal surfaces for $AB$, one connected and one disconnected. By disconnected, we mean that $S(AB)=S(A)+S(B)$, and hence $I(A:B)$ vanishes at classical order~\cite{Headrick2010}. On the disconnected branch, no component of the entanglement wedge meets both $A$ and $B$, so the cross-section vanishes, i.e., $EW_d=0$. The two competing surfaces are spacelike separated, so their areas can be jointly resolved semiclassically~\cite{MarolfWang2020}. We assume a finite area gap to all other candidates. 

The connected wedge is selected when $\Delta=A_2-A_1>0$. As in \Eqref{eq:avg}, $p_c=\Pr_\psi(\Delta>0)$ is the probability of being in the connected phase in the original state. We resolve only the sign of $\Delta$, retaining a coherent sum over areas within each branch. We conjecture that the connected branch contributes its classical answer $2EW_c$ weighted by $p_c$. Here $EW_c$ is the classical cross-section of the connected wedge in Planck units. We neglect the $O(\sqrt G)$ spread in its geometric area since it only leads to subleading $O(G^{-1/2})$ fluctuations in $EW_c$.

As we vary the boundary data across the transition, the mean gap $\bar\Delta$ changes sign. In fixed AdS units, take the standard deviation to be $s_\Delta=\sigma_\Delta\sqrt G$ with finite $\sigma_\Delta>0$. For $|\bar\Delta|\lesssim s_\Delta$, a finite fraction of the wavefunction can lie on each side of $\Delta=0$ even as $G\to0$. We assume a smooth limiting distribution for the rescaled gap.

To evaluate $p_c$, we expand the fixed-area action to quadratic order about the classical geometry~\cite[Sec.~3.3]{MarolfWang2020}. Integrating the resulting Gaussian over $\Delta>0$ gives the transition predicted by our conjecture,
\begin{equation}
 \boxed{\begin{aligned}
 S_R(A:B)&=2p_c\,EW_c+o(G^{-1}),\\
 p_c&=\frac12\left[1+\operatorname{erf}\!\left(\frac{\bar\Delta}{\sqrt2\,s_\Delta}\right)\right]+o(1).
 \end{aligned}}
 \label{eq:main}
\end{equation}
Only the second line uses the Gaussian approximation. At $\bar\Delta=0$, we then obtain half the classical connected answer at leading order [\figref{fig:cut-conventions}(b)].

\section{Argument for the conjecture}
\label{sec:argument}
\subsection{Decomposing into branches}
\label{sec:branch-decomposition}

We first show that the connected and disconnected branches give an effective direct sum on $R=AB$. The fixed-area transition, where higher $k$ sectors can contribute at leading order, has width $O(G)$ in $\Delta$~\cite{AFLR2022II}. Crucially, only a vanishing fraction of a semiclassical state of width $O(\sqrt G)$ lies in this region and can thus safely be removed.

In detail, we choose the discarded strip $|\Delta|\le w_G$ to be wider than the fixed-area transition, keeping $w_G\ll\sqrt G$. Its probability $\epsilon$ is then $o(1)$ because $\Delta/\sqrt G$ has a smooth limiting distribution. Removing the strip changes the state by $O(\sqrt{\epsilon})$ in norm and hence $S_R$ by $o(G^{-1})$ by continuity~\cite{AkersRath2020,Audenaert2007}. Here we assume $\log\dim(BB^*)=O(G^{-1})$ (Appendix~\ref{app:branch-estimates}). Projecting $|\psi\rangle$ onto $\Delta>w_G$ or $\Delta<-w_G$ gives the normalized branches $|\psi_c\rangle,|\psi_d\rangle$ with weights $p_c,p_d$ up to errors of $O(\epsilon)$. We focus on the transition region, where both probabilities remain of order one.

A direct sum is obtained if both $R$ and $\bar R$ can distinguish the two branches, i.e., we want their fidelities
\[
 F_X=\|\sqrt{\rho_X^c}\sqrt{\rho_X^d}\|_1,\qquad X=R,\bar R,
\]
to vanish as $G\to0$. Here $\rho_X^i$ is the reduction of $|\psi_i\rangle$ to $X$, and we write $\rho_i=\rho_R^i$. For clarity, take the spectrum of each fixed-area component to be flat~\cite{DongHarlowMarolf2019,AkersRath2019}. Approximate flatness suffices for the fidelity estimate (Appendix~\ref{app:branch-estimates}).

Following Refs.~\cite{AkersPenington,PeningtonRath2025}, we assume that $R$ can measure $A_2$ and $\bar R$ can measure $A_1$ by entanglement wedge reconstruction~\cite{JLMS2015,DongHarlowWall2016,Harlow2017RT,CotlerEtAl2019} [\figref{fig:cut-conventions}(a)]. For concreteness, resolve $A_1$ and $A_2$ into bins of width $\delta A=G$. Suppose $R$ measures $A_2=a$. Both branches can lead to this outcome. However, they differ in how many Schmidt states carry their weight at that same $a$. A disconnected component is maximally mixed on a subspace of dimension $D=e^{a/(4G)}$. A connected component with $A_1=a_j<a-w_G$ instead occupies a subspace $V_j$ of dimension $e^{a_j/(4G)}$.

Now project onto the span of \emph{all} the retained connected subspaces with projector $\Pi$. Every connected amplitude passes this test, including their coherent sum. For a flat disconnected component $\sigma_d$, each occupied Schmidt state has weight $1/D$,\footnote{More generally, Cauchy--Schwarz gives\formulaspace $\Tr(\Pi\sigma_d)\le\sqrt{\rank\Pi\,\Tr(\sigma_d^2)}$.} giving the bound
\[
 \Tr(\Pi\sigma_d)\le\frac{\rank\Pi}{D}
 \lesssim \sum_{j=1}^{N} e^{(a_j-a)/(4G)}
 \le N e^{-w_G/(4G)},
\]
where $N$ counts the occupied $A_1$ bins on the connected branch at fixed $A_2=a$. Since $A_1<a-w_G$ and each bin has width $G$, we have $N=O(G^{-1})$. Choosing $G\log(1/G)\ll w_G$ therefore gives $N e^{-w_G/(4G)}=o(1)$ for any relative orientation of the subspaces. The complement applies the same test at fixed $A_1$. There the disconnected components have $A_2<A_1-w_G$, so it projects onto the span of their smaller subspaces.

Reading $A_2$ and applying $\Pi$ in the measured bin gives a binary test on $R$. With exact area readout, the connected branch passes with probability one. At fixed $A_2$, distinct $A_1$ bins are orthogonal on $\bar R$, so the disconnected pass probability $q_R$ is a weighted average of the component probabilities and is $o(1)$. A measurement can only increase fidelity, so $F_R\le\sqrt{q_R}$ from the two outcome distributions. On $\bar R$ the test accepts the disconnected branch, with a similarly vanishing probability of accepting the connected branch. Allowing area reconstruction errors whose total effect on these probabilities is $o(1)$, we obtain
\[
 F_R=o(1),\qquad F_{\bar R}=o(1).
\]

Tracing out $\bar R$ leaves an interference term with trace norm $\|\Tr_{\bar R}|\psi_c\rangle\langle\psi_d|\|_1=F_{\bar R}$. Including its adjoint and restoring the strip gives
\[
 \|\rho_{AB}-p_c\rho_c-p_d\rho_d\|_1
 \le 2\sqrt{p_c p_d}\,F_{\bar R}+O(\sqrt{\epsilon}) .
\]
The measurement on $R$ now gives the direct sum. Since $F_R=o(1)$, restricting each branch to its corresponding outcome costs $o(1)$ in trace norm. The normalized restrictions $\hat\rho_c,\hat\rho_d$ have orthogonal supports on $AB$, and
\[
 \bigl\|\rho_{AB}-
       (p_c\hat\rho_c\oplus p_d\hat\rho_d)\bigr\|_1=o(1).
\]
To control the square root for the original branches, set $M=\sqrt{p_c}\sqrt{\rho_c}+\sqrt{p_d}\sqrt{\rho_d}$. Squaring $M$ gives $p_c\rho_c+p_d\rho_d$ and two cross terms, each of trace norm $\sqrt{p_cp_d}\,F_R$. Combining this with the interference bound above, the Powers--St{\o}rmer inequality~\cite{PowersStoermer1970} gives
\begin{equation}
 \label{eq:root-bound}
 \begin{aligned}
 \|\sqrt{\rho_{AB}}-M\|_2^2
 &\le \|\rho_{AB}-M^2\|_1\\
 &\le 2\sqrt{p_cp_d}\,(F_R+F_{\bar R})+O(\sqrt{\epsilon}).
 \end{aligned}
\end{equation}
Denote the canonical purifications of the two branches by $|c\rangle=|\sqrt{\rho_c}\rangle$ and $|d\rangle=|\sqrt{\rho_d}\rangle$. Since both fidelities and $\epsilon$ vanish, vectorizing \Eqref{eq:root-bound} gives
\begin{equation}
 |\sqrt{\rho_{AB}}\rangle
   =\sqrt{p_c}\,|c\rangle+\sqrt{p_d}\,|d\rangle+o(1)
 \label{eq:branch-root}
\end{equation}
in vector norm.

\subsection{Entropy of the coherent branches}
\label{sec:entropy-branches}
We still need to estimate the entropy of the coherent superposition in \Eqref{eq:branch-root} across $AA^*:BB^*$~\cite{Gour2007}. Although $|\psi\rangle$ is peaked on a single geometry, doubling the two competing wedges gives distinct geometries~\cite{DuttaFaulkner2019}. Near the transition both can have order-one weight in the canonical purification, as in the gravitational path integral for the PSSY model~\cite{AFLR2022Page}.

Can $BB^*$ measure the area of its RT surface without knowing which wedge was doubled? This surface is the doubled cross-section in one geometry and is empty in the other. In each semiclassical branch, the JLMS relation suggests measuring the modular Hamiltonian, whose leading term is this area in Planck units~\cite{JLMS2015}. We are thus led to ask how a single modular Hamiltonian acts on a superposition of spacetimes~\cite{DongMarolfRathJLMS2026,DongMarolfRathFlow2026}.

For $i=c,d$, let $\omega_i$ be the $BB^*$ marginal of $|i\rangle$ and $S_i=S(\omega_i)=S_R(\rho_i)$. We choose the modular Hamiltonian $K=-\log\omega$ of the incoherent mixture $\omega=p_c\omega_c+p_d\omega_d$, restricted to its support.

The superposition $\sqrt{p_c}\,|c\rangle+\sqrt{p_d}\,|d\rangle$ has squared norm $z=1+o(1)$ since $|\langle c|d\rangle|\le F_R$. Let $\sigma$ be its normalized $BB^*$ marginal. Changing the relative sign between $|c\rangle$ and $|d\rangle$ gives the positive unnormalized marginal $2\omega-z\sigma$. Hence $z\sigma\le 2\omega$ and the relative entropy $D(\sigma\Vert\omega)\le\log(2/z)$. It follows that
\[
 \begin{aligned}
 zS(\sigma)&=z\Tr(\sigma K)+O(1)\\
 &=S(\omega)+2\sqrt{p_cp_d}\,\mathrm{Re}\langle c|K|d\rangle+O(1).
 \end{aligned}
\]
Thus measuring $K$ gives $S(\sigma)$ on average up to $O(1)$ corrections. Since $S(\omega)$ differs from $p_c S_c+p_d S_d$ by at most $\log 2$, it remains to bound the interference term. In either branch, $\omega\ge p_i\omega_i$ implies
\[
 \langle i|K|i\rangle=S_i+D(\omega_i\Vert\omega)\le S_i-\log p_i.
\]
If $S_d=o(G^{-1})$, outcomes of order $G^{-1}$ thus have vanishing probability in the disconnected branch, even when $p_d$ is of order one. Since $K\ge0$, Cauchy--Schwarz gives
\[
 |\langle c|K|d\rangle|\le
 \sqrt{(S_c-\log p_c)(S_d-\log p_d)}.
\]
For $S_c=O(G^{-1})$ this is $o(G^{-1})$. Restoring the norm error in \Eqref{eq:branch-root} by continuity gives
\begin{equation}
 S_R(\rho_{AB})=p_c\,S_R(\rho_c)+o(G^{-1}).
 \label{eq:average}
\end{equation}

\subsection{The gravitational replica argument}
\label{sec:branch-replica}
Before taking boost moments we smooth the projection over $w_G$, changing the state by $o(1)$ in norm. The mean boost shifts by $O(\sqrt G)$. Any fixed fraction of the probability remains within $O(\sqrt G)$ of the initial mean. The rms width can be larger but remains $o(1)$ (Appendix~\ref{app:boost-window}). We therefore expect each branch, including its cross-section, to remain semiclassical.

We thus expect the Dutta--Faulkner saddle for the selected wedge to continue to dominate in the von Neumann limit~\cite{DuttaFaulkner2019}. In the connected branch, the minimal surface in the doubled wedge consists of two copies of the cross-section~\cite{MarolfSewing2019}, giving $S_R(\rho_c)=2EW_c+o(G^{-1})$. In the disconnected branch the cross-section vanishes, giving $S_R(\rho_d)=o(G^{-1})$. With these branch entropies, \Eqref{eq:average} gives $S_R(\rho_{AB})=2p_c\,EW_c+o(G^{-1})$.

\section{Examples}
\label{sec:examples}
\subsection{Four-boundary wormhole}
\label{sec:four-boundary-wormhole}
\begin{figure}[!t]
\centering
\begin{tikzpicture}[
  x=.00094\columnwidth,y=-.00094\columnwidth,
  font=\footnotesize,inner sep=0pt,outer sep=0pt,
  bond/.style={draw=black,line width=.55pt},
  vertex/.style={draw=black,line width=.55pt,minimum width=17pt,minimum height=15pt}]
  \definecolor{leftpants}{RGB}{96,216,55}
  \definecolor{rightpants}{RGB}{21,229,206}
  \begin{scope}
    \clip (15,39) -- (505,39) -- (505,270) -- (492,270) --
          (492,310) -- (28,310) -- (28,270) -- (15,270) -- cycle;
    \node[anchor=north west] at (0,0)
      {\includegraphics[width=.4888\columnwidth]{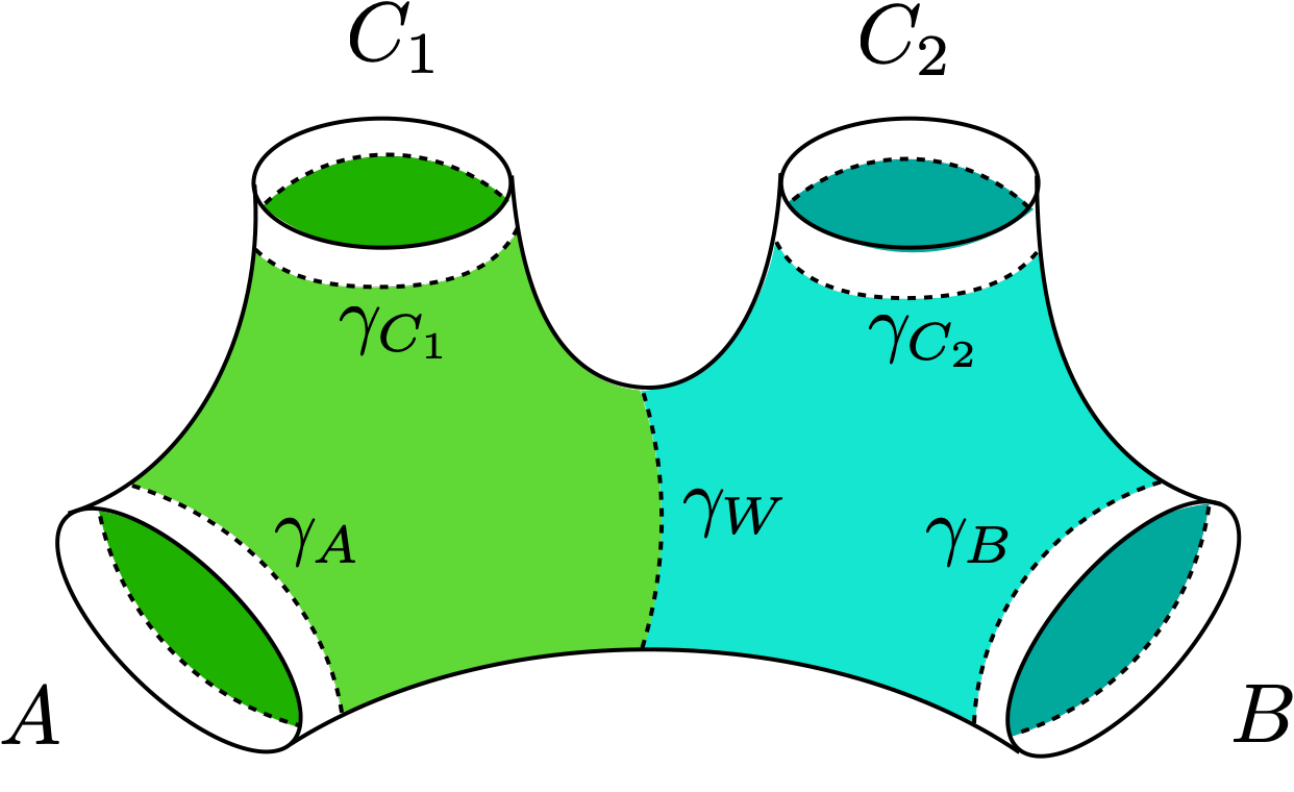}};
    \fill[leftpants] (134,121) rectangle (181,147);
    \fill[leftpants] (109,205) -- (147,205) -- (147,231) --
                    (116,231) -- (109,217) -- cycle;
    \fill[rightpants] (347,125) rectangle (395,150);
    \fill[rightpants] (370,206) rectangle (409,231);
    \fill[rightpants] (272,194) rectangle (318,220);
  \end{scope}
  \node at (155,145) {$\bar R_1$};
  \node at (365,145) {$\bar R_2$};
  \node at (136,215) {$A$};
  \node at (384,215) {$B$};
  \node at (296,205) {$E$};

  \node[vertex,fill=leftpants]  (lefttensor) at (673,200) {$T_1$};
  \node[vertex,fill=rightpants] (righttensor) at (928,200) {$T_2$};
  \node[draw=black,fill=white,inner xsep=2.4pt,inner ysep=2.5pt,
        line width=.5pt,font=\scriptsize] (sewing) at (800.5,200) {$W_{xy,e}$};
  \draw[bond] (568,200) -- (lefttensor.west)
              (lefttensor.east) -- node[above=1.4pt,font=\scriptsize] {$d_e$} (sewing.west)
              (sewing.east) -- (righttensor.west)
              (righttensor.east) -- (1033,200);
  \draw[bond] (lefttensor.north) -- (673,95)
              (righttensor.north) -- (928,95);
  \node[anchor=east] at (561,200) {$A$};
  \node[anchor=west] at (1040,200) {$B$};
  \node[anchor=south] at (673,87) {$\bar R_1$};
  \node[anchor=south] at (928,87) {$\bar R_2$};
\end{tikzpicture}
\caption{Four-boundary wormhole (left) and its two-tensor model (right). The cuff of area $E$ gives a bond of dimension $d_e$, sewn with twist unitary $W_{xy,e}$.}
\label{fig:networks}
\end{figure}
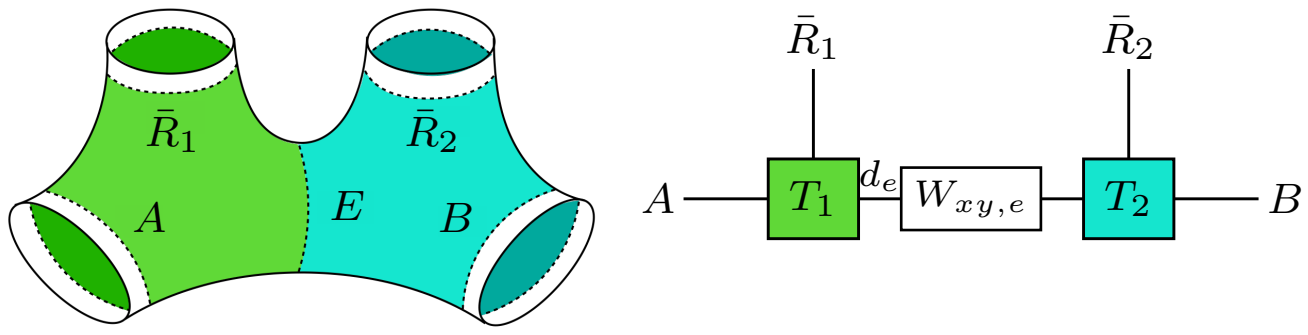

The time-symmetric four-boundary wormhole in \figref{fig:networks} is a quotient of $\mathrm{AdS}_3$~\cite{Brill1996,AminneborgEtAl1998,SkenderisVanRees2011}. Its moduli are the four outer horizon areas, the internal cuff area $E$, and the relative twist $\tau$ of the two pairs of pants~\cite{Krasnov2000,Krasnov2003,BalasubramanianEtAl2014,MarolfMaxfieldPeachRoss2015,CostelloZwiebach2019}. We trace out $\bar R=\bar R_1\bar R_2$ and choose $E<\min(A,B)$ with only two competing extremal surfaces of areas $A_1=\bar R_1+\bar R_2$ and $A_2=A+B$ (Appendix~\ref{app:two}). For $\Delta=A_2-A_1>0$ the cuff is the cross-section of the connected wedge~\cite{AFLR2022II}. For $\Delta<0$ the wedge disconnects.

This geometry lets us compare directly with the fixed-area calculation~\cite{AFLR2022II} and test the replica argument of \secref{sec:branch-replica}. The five cuffs are disjoint and their area operators commute~\cite[Sec.~2.3]{RamchanderSoni2026}. Selecting $\Delta>0$ therefore leaves a coherent sum over $E$ in which we can compute $S_R(\rho_c)$ explicitly.

The four-boundary state prepared by the CFT path integral~\cite{SkenderisVanRees2011,BalasubramanianEtAl2014} can be written in terms of OPE coefficients~\cite{Sonoda1988,BaoGengJiang2025} as
\[
 |\Psi\rangle \propto \sum_{i,j,k,l,s} C_{ijs}\,C_{skl}\,
 |\mathcal B_{ijkl;s}\rangle .
\]
The two pairs of pants supply the tensors $T_1$ and $T_2$ in \figref{fig:networks}. The open legs $i,j,k,l$ label $A,\bar R_1,B,\bar R_2$, while the internal primary $s$ is summed over. The block state includes descendants and depends on the sewing moduli~\cite{ChandraHartman2023,BaoGengJiang2025}.

Using the proposed map from primary weights to cuff areas~\cite{RamchanderSoni2026}, we group primaries into narrow area and spin windows. We assume that the conformal blocks vary smoothly with the conformal weights and neglect the contribution of descendants to the leading reflected entropy. For exterior windows $x,y$ and internal window $e$, we retain the twist through the unitary $W_{xy,e}$. We model the normalized heavy OPE coefficients for distinct triples as independent complex Gaussians~\cite{BelinDeBoer2021,ChandraCollierHartmanMaloney2022,ChandraHartman2023,BaoGengJiang2025}.\footnote{For an individual CFT this requires control of non-Gaussian OPE moments~\cite{BelinDeBoerLiska2022,deBoerLiskaPost2024}.} The exterior windows are orthogonal, so $AB$ can measure $A_2$ and $\bar R_1\bar R_2$ can measure $A_1$. Fixing all five windows recovers the network of Ref.~\cite{AFLR2022II}, since either Haar vertex can absorb the twist. A semiclassical state sums the windows coherently with an $O(\sqrt G)$ spread and allows correlations among all five areas.

As expected from the doubled-wedge picture, the cuff appears twice in the connected purification~\cite{AFLR2022II,AFLR2024III}. Appendix~\ref{app:two} shows that, to leading order, each copy retains the original cuff-area distribution conditioned on $\Delta>0$. For $p_c$ bounded away from zero this gives
\begin{equation}
 S_R(\rho_c)=\frac{\langle E\mid\Delta>0\rangle_\psi}{2G}
             +o(G^{-1})=2EW_c+o(G^{-1}).
 \label{eq:connected-cuff}
\end{equation}

\begin{figure*}[!t]
\centering
\includegraphics[width=\textwidth]{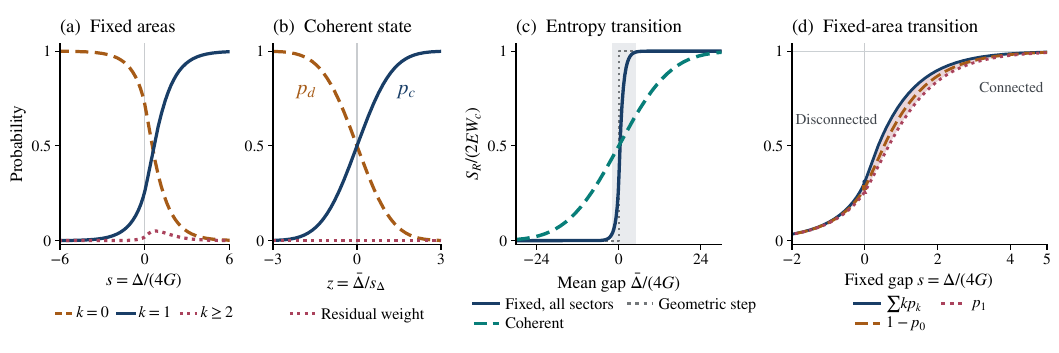}
\caption{(a) Fixed-area sector weights~\cite{AFLR2022II}. (b) Gaussian prediction for $p_d$ and $p_c$. The residual weight (dotted) vanishes at leading order. (c) Fixed-area entropy (solid), \Eqref{eq:main} for $s_\Delta/(4G)=12$ (dashed) and geometric step (dotted). (d) Detail of (c). Shading gives $\sum_{k\ge2}k p_k$.}
\label{fig:transition}
\end{figure*}

For fixed areas, \figref{fig:transition} uses the Temperley--Lieb limit~\cite{AFLR2022II}. We first take the exterior dimensions large at fixed ratios, then the cuff dimension large. At the crossing, $\sum_k k p_k\simeq0.311$. The $k\ge2$ sectors carry $2.0\%$ of the weight but supply $16.5\%$ of the entropy. Counting each $k\ge1$ sector once still misses $10.0\%$.

For a semiclassical state the two branches in \Eqref{eq:branch-root} exhaust the leading weight. The $O(G)$ region may affect subleading terms.

Combining \Eqref{eq:connected-cuff} with \Eqref{eq:average} gives
\begin{equation}
 S_R(A:B)=\frac{1}{2G}\big\langle E\,\1_{A+B>\bar R_1+\bar R_2}\big\rangle_\psi
          +o(G^{-1}).
 \label{eq:two-result}
\end{equation}
The average is over the original joint distribution of the five areas. The result holds in probability and in mean over the Gaussian tensors. At leading order it reduces to our prediction in \Eqref{eq:main}, $S_R=2p_c\,EW_c$.

\subsection{Two intervals in the vacuum}
\label{sec:vacuum-prediction}
For intervals $[x_1,x_2]$ and $[x_3,x_4]$ with\formulaspace $x_1<x_2<x_3<x_4$, let $u=x_{12}x_{34}/(x_{13}x_{24})$, where $x_{ij}=x_i-x_j$. In the vacuum of a holographic CFT$_2$, smoothing is expected near $u=\tfrac12$~\cite[Sec.~6]{KusukiTamaoka2020}. At large central charge $c$ and fixed $y=\sqrt c\,(u-\tfrac12)$, \Eqref{eq:main} and the area-gap variance~\cite[Eq.~(5.19)]{MarolfWang2020} give
\begin{equation}
 \frac{S_R}{c}\ \longrightarrow\
 \frac{\log(3+2\sqrt2)}{6}\,
 \left[1+\operatorname{erf}\!\left(\frac{y}{\sqrt{3\log 2}}\right)\right].
 \label{eq:intervals}
\end{equation}
The predicted width in $u$ is $O(c^{-1/2})$, with\formulaspace $S_R/c=\log(1+\sqrt2)/3+o(1)$ at the midpoint.

\section{Discussion}
\label{sec:discussion}
We stated our conjecture for semiclassical coherent states but for the argument in \secref{sec:branch-decomposition}, only the gap $\Delta$ needs to fluctuate enough that the discarded strip has vanishing probability. For instance, a single fluctuating outer area can suffice~\cite{AFLR2022Page}.

Our conjecture also naturally generalizes to the case when the cross-section jumps between two nonzero values,
\[
 S_R(A:B)=2\bigl(p_{<}\,EW_{<}^{\rm cl}+p_{>}\,EW_{>}^{\rm cl}\bigr)+o(G^{-1}).
\]
Here $p_{<}=\Pr_\psi(A_1<A_2)$ and $p_{>}=\Pr_\psi(A_1>A_2)$, with $EW_{<}^{\rm cl}$ and $EW_{>}^{\rm cl}$ the classical cross-sections of the respective wedges. A cross-section can intersect the competing extremal surface, so their area operators need not commute~\cite{KaplanMarolf2022,HeldEtAl2024} (Appendix~\ref{app:competing-cut}). We therefore evaluate each classical cross-section in its own branch without interpreting it as an expectation value.

What replaces the small disconnected entropy? If $BB^*$ perfectly distinguishes the branches, the mixture on $AA^*$ has entropy within $\log 2$ of the weighted average~\cite{Gour2007}. More generally, it suffices that one branch have capacity of entanglement~\cite{deBoerCapacity2019}
\[
 V_i=\Tr\omega_i(-\log\omega_i-S_i)^2=o(G^{-2}).
\]
The capacity is the variance of $-\log\omega_i$ in branch $i$. By \Eqref{eq:log-bound}, $\|(K-S_i)|i\rangle\|\le\sqrt{V_i}+O(1)$. The small branch overlap then suppresses interference (Appendix~\ref{app:branch-estimates}). If both branches satisfy the bound, $K$ distinguishes different classical areas. We expect $V_i=O(G^{-1})$ for a smooth $O(G^{-1})$ saddle expansion of $\log\Tr\omega_i^n$ through two derivatives at $n=1$.

We verified in Lean the finite-dimensional quantum information arguments of Secs.~\ref{sec:branch-decomposition} and~\ref{sec:entropy-branches}, including the extension using the capacity of entanglement. Starting from the Gaussian distribution of the tensors in \Eqref{eq:ensemble}, we proved \Eqref{eq:two-result} in mean and in probability. The formalization makes the assumptions explicit.

\label{main:end}
\section*{Acknowledgments}
I thank Ven Chandrasekaran for providing a ChatGPT Pro account. I am grateful to the people of India for their support of basic science. This work is supported by the Department of Atomic Energy, Government of India, under Project Identification Number RTI-4012.

\section*{Data Availability}
The \href{https://doi.org/10.5281/zenodo.25302030}{Zenodo} archive~\cite{RathPageCurveLean} contains the Lean proofs, precise theorem statements, a guide linking them to this Letter, instructions for independent verification, and the data and code for \figref{fig:transition}.

\bibliographystyle{apsrev4-2}
\bibliography{reflected_entropy_fluctuating_areas_prl}

\onecolumngrid
\clearpage
\begin{center}
 {\large\bfseries End Matter}
\end{center}
\twocolumngrid
\appendix
\renewcommand{\theHsection}{endmatter.\Alph{section}}
\renewcommand{\theHsubsection}{\theHsection.\arabic{subsection}}
\setcounter{equation}{0}
\numberwithin{equation}{section}
\renewcommand{\theequation}{\Alph{section}\arabic{equation}}
\renewcommand{\theHequation}{endmatter.\Alph{section}.\arabic{equation}}
\section{Estimates for the selected branches}
\label{app:boost-window}
\label{app:branch-estimates}
\emph{Entropy continuity.} We assume\formulaspace $\log\dim(BB^*)=O(G^{-1})$ after any truncation, with negligible entropy in the tails. In infinite dimensions a common energy constraint suffices if Winter's bound~\cite[Lemma~15]{Winter2016} gives an $o(G^{-1})$ error.

\emph{Approximate flatness.} In a common bin let $s,l$ label the components with smaller and larger values of $\min(A_1,A_2)$, respectively. H\"older's inequality gives $F(\sigma_s,\sigma_l)\le\exp[(S_{2/3}(\sigma_s)-S_2(\sigma_l))/4]$. If each R\'enyi entropy agrees with the corresponding minimal area divided by $4G$ up to a uniform $o(w_G/G)$ error, this is at most $\exp[-w_G/(16G)+o(w_G/G)]$. Expanding the two branch amplitudes costs at most a polynomial in the number of bins, which the choice of $w_G$ in \secref{sec:branch-decomposition} absorbs~\cite{PeningtonRath2025}.

\emph{Conjugate boost.} For $\psi=|\psi|e^{i\phi/G}$ and $\eta=-iG\partial_\Delta$, the amplitude derivative integrates to zero, giving mean boost $\mu=\langle\phi'\rangle_\psi$. Let $\sigma_\eta=O(\sqrt G)$ be its standard deviation. A real window $0\le h\le1$ selects $h\psi/\sqrt P$ with $P=\langle h^2\rangle_\psi$ bounded away from zero. Its mean is $\mu_h=\langle h^2\phi'\rangle_\psi/P$. Since $\Var_\psi(h^2)\le P(1-P)$ and $\Var_\psi(\phi')\le\sigma_\eta^2$, Cauchy--Schwarz gives
\[
 |\mu_h-\mu|\le\sigma_\eta\sqrt{(1-P)/P}=O(\sqrt G).
\]
The product rule gives $\|(\eta-\mu)h\psi\|\le\sigma_\eta+G\|h'\psi\|$. For $|h'|\lesssim1/w_G$ and $G\log(1/G)\ll w_G\ll\sqrt G$, the rms deviation about $\mu$ in the selected branch is $O((\sqrt G+G/w_G)/\sqrt P)=o(1)$.

Smoothing the edge instead over $\delta\sqrt G$ changes the normalized state by $O(\sqrt\delta)$ in norm, since the rescaled gap density is bounded there. The product rule now gives rms deviation $O_\delta(\sqrt G)$. For any fixed $0<f<1$, first choose $\delta$ small. Chebyshev's inequality then puts at least a fraction $f$ of the original branch probability within $K_f\sqrt G$ of $\mu$, with $K_f$ independent of $G$.

\emph{Two nonzero cross-sections.} Take either branch $i$ and let $K_i=-\log\omega_i$. The capacity $V_i=\|(K_i-S_i)|i\rangle\|^2$ is also $\partial_n^2\log\Tr\omega_i^n|_{n=1}$. For the mixture $\omega$ and $K=-\log\omega$ of Sec.~\ref{sec:entropy-branches},
\begin{equation}
 \|(K-K_i)|i\rangle\|^2\le p_i^{-1}-1.
 \label{eq:log-bound}
\end{equation}
In eigenbases of $\omega_i$ and $\omega$ with eigenvalues $a,b$, the left side is $\sum_{a,b}a|\langle a|b\rangle|^2\log^2(a/b)$. Using $\log^2 x\le 4\sinh^2(\tfrac12\log x)=x+x^{-1}-2$ bounds it by $\Tr(\omega_i^2\omega^{-1})-1$. Only $a,b>0$ contribute since $\omega\ge p_i\omega_i$. On the support of $\omega$, $\omega^{-1/2}\omega_i\omega^{-1/2}\le p_i^{-1}\mathbf 1$. Interchanging the two factors $\omega^{-1/2}\sqrt{\omega_i}$ and its adjoint gives $\sqrt{\omega_i}\,\omega^{-1}\sqrt{\omega_i}\le p_i^{-1}\mathbf 1$, proving \Eqref{eq:log-bound}. For the other branch $j$,
\[
 |\langle j|K|i\rangle|\le S_i|\langle j|i\rangle|
 +\sqrt{V_i}+\sqrt{p_i^{-1}-1}.
\]
For $p_i$ of order one this is $o(G^{-1})$ by \secref{sec:branch-decomposition} if $G^2V_i\to0$. Thus \secref{sec:entropy-branches} gives $S_R=\sum_i p_i S_i+o(G^{-1})$. Applying \secref{sec:branch-replica} to each branch gives the conjecture in \secref{sec:discussion}.

\section{The connected cross-section in the two-tensor network}
\label{app:two}
Let $x=(\alpha,\beta)$ and $y=(\gamma,\delta)$ label the exterior windows on $AB$ and $\bar R_1\bar R_2$, of dimensions $D_x=a_\alpha b_\beta$ and $\bar D_y=r_{1,\gamma} r_{2,\delta}$. The amplitude from $y$ to $x$ in \figref{fig:networks} is
\begin{equation}
 \mathcal T_{xy}=\sum_{e,h,k}\frac{\psi_{xy,e}(W_{xy,e})_{hk}}
              {\sqrt{D_x \bar D_y d_e}}\,(T_1)^h_{\alpha\gamma,e}\otimes(T_2)^k_{\beta\delta,e}.
 \label{eq:ensemble}
\end{equation}
The complex amplitudes $\psi_{xy,e}$ include the block envelope and phases, with $\sum_{x,y,e}|\psi_{xy,e}|^2=1$. Each window of area $J$ has $\log d_J=J/(4G)+O(\log(1/G))$. The two tensors have independent standard complex Gaussian entries reused for identical local indices. Disjoint exterior windows avoid permutation-related OPE triples. For prescribed unitaries $W_{xy,e}$, one Gaussian contraction gives $\E\|\mathcal T_{xy}\|_F^2=\sum_e|\psi_{xy,e}|^2$. We sum the cuff amplitudes coherently before forming $\rho_{AB}=\mathcal T\mathcal T^\dagger/\Tr(\mathcal T\mathcal T^\dagger)$.

For $J\in\{A,B,\bar R_1,\bar R_2,E\}$, $J_0$ denotes the classical value, equal at leading order to the unconditioned mean $\langle J\rangle_\psi$. Retain $N=\mathrm{poly}(1/G)$ tuples in a shrinking neighborhood of these values, with $o(1)$ tails in probability and mean cuff area. We require fixed margins $A_0,B_0>E_0$, $A_0+E_0>\bar R_{1,0}$, $B_0+E_0>\bar R_{2,0}$ and a gap to other network cuts. For example, take $(A_0,B_0,\bar R_{1,0},\bar R_{2,0},E_0)=(1.3,1.7,1.4,1.6,0.8)$ in AdS units. Both competing network cuts have area $3$, the mixed cuts have areas $3.7$ and $3.9$, and a closed geodesic crossing the cuff collar has area above $3.24$~\cite{CostelloZwiebach2019}.

Discard $|4G\log(D_x/\bar D_y)|\le w_G$ and put $q=e^{-w_G/(4G)}$. This shifts the strip edges in \secref{sec:branch-decomposition} by at most $O(G\log(1/G))=o(w_G)$. At fixed $x$ the connected columns ($D_x\ge \bar D_y/q$) span at most $NqD_x$ dimensions. For a disconnected tuple ($D_x\le q\bar D_y$) of unit mean squared norm, the four pairings give the purity of its unnormalized reduction $\sigma$ on $AB$,
\[
 \E\Tr\sigma^2=\frac1{D_x}+\frac1{\bar D_y}
 +\frac1{a_\alpha r_{2,\delta}d_e}+\frac1{b_\beta r_{1,\gamma}d_e}.
\]
The cut margins give $\E\Tr\sigma^2=O(D_x^{-1})$. By Cauchy--Schwarz its mean weight on the connected span is at most $\sqrt{NqD_x\,\E\Tr\sigma^2}$, even with shared entries. This vanishes after polynomial sums. At fixed $y$ the complement exchanges the branches in the same test.

Let $X=[X_y]_y$ collect the connected columns, grouped by $y$, and put $a_{y,e}=\sum_{x:\,\mathrm{connected}}|\psi_{xy,e}|^2$, $a_y=\sum_e a_{y,e}$. For the subnormalized connected state we find
\begin{equation}
 \E\left\|\sqrt{XX^\dagger}-\sum_{y:a_y>0}\sqrt{\bar D_y/a_y}\,X_yX_y^\dagger\right\|_F^2=o(1).
 \label{eq:bridge}
\end{equation}
To see this, write $X=U\sqrt\Omega$ with $U=[\sqrt{\bar D_y/a_y}\,X_y]_{a_y>0}$ and $\Omega=\bigoplus_{a_y>0}(a_y/\bar D_y)I_{\bar D_y}$. Set $H=U^\dagger U-I$, $\eta=\E\Tr(\Omega H^2)$ and $M=U\sqrt\Omega\,U^\dagger$. Since $M^2-XX^\dagger=XHX^\dagger$, Powers--St{\o}rmer gives
\begin{equation}
 \begin{aligned}
 \E\|\sqrt{XX^\dagger}-M\|_F^2
 &\le\E\Tr(X|H|X^\dagger)\\
 &\le\sqrt{\Tr(\Omega)\,\eta}+\eta .
 \end{aligned}
 \label{eq:weighted-gram}
\end{equation}
The last step uses $U^\dagger U=I+H$ and Cauchy--Schwarz. In $\eta$ the identity pairing cancels, exchanging both vertices costs $q$, and exchanging one costs at most $\epsilon_{\rm mix}=\max\{r_{1,\gamma}/a_\alpha,r_{2,\delta}/b_\beta\}/\min_e d_e$ over retained tuples~\cite{AFLRRTNIV}. Thus $\eta\le\mathrm{poly}(N)(q+2\epsilon_{\rm mix})=o(1)$. The same estimate controls normalization since
\[
 \E|\Tr(X^\dagger X)-\Tr\Omega|
 =\E|\Tr(\Omega H)|\le\sqrt{\Tr(\Omega)\,\eta}=o(1).
\]
The analogous row estimate approximates the disconnected root by exterior identities of polynomial Schmidt rank. The branches have disjoint support in $(x,y)$ and the discarded strip has vanishing mean squared norm. Thus $\E\bigl|\|\mathcal T\|_F^2-1\bigr|=o(1)$.

Contracting each vertex with its conjugate over the traced leg maps the cuffs in $X_y$ and $X_y^\dagger$ into $AA^*$ or $BB^*$. The identity contractions at one or both vertices have mean squared norm bounded by $\mathrm{poly}(N)(\epsilon_{\rm mix}+q)$, by the same cut margins. Subtracting these contractions gives centered maps $F_A,F_B$ with $\E F_A^\dagger F_A=\E F_B^\dagger F_B=I$ on their respective domains. For the left map $F_A$ and $d_{\min}=\min_e d_e$, the eighth Gaussian moment gives $\E\|F_A^\dagger F_A-I\|_F^2/d_{\min}^2\le 8s^{10}d_{\min}/\min_\alpha a_\alpha$. Here $s=e^{o(1/G)}$ bounds the window counts and dimension ratios within each leg. On the right, replace $a_\alpha$ by $b_\beta$. Both bounds vanish since $A_0,B_0>E_0$. Unitarity within each cuff block bounds the purity of the normalized doubled-cuff marginal $\nu$ by $1/d_{\min}^2$. For the polar isometry $V_A$,
\[
 \Tr[\nu(F_A-V_A)^\dagger(F_A-V_A)]
 \le \|F_A^\dagger F_A-I\|_F\sqrt{\Tr\nu^2},
\]
by $(\sqrt x-1)^2\le|x-1|$. Independence and the mean Gram identities thus let us replace both maps successively by isometries with $o(1)$ norm error. This uses joint moments through eighth order at each vertex.

Unitarity of $W_{xy,e}\otimes\overline W_{x'y,f}$ gives the weight of the two cuff windows and its marginal,
\begin{equation}
 P_{ef}=\sum_{y:a_y>0}\frac{a_{y,e}a_{y,f}}{a_y},
 \qquad \sum_f P_{ef}=\sum_y a_{y,e}.
 \label{eq:marginal}
\end{equation}
The total weight is $p_c+o(1)$. The cuffs fluctuate independently at fixed $y$ and can be correlated after summing over $y$. At fixed $(e,f)$ the largest Schmidt probability is at most $1/(d_ed_f)$ and the rank at most $d_ed_f\,\mathrm{poly}(N)$, giving entropy $\log(d_ed_f)+O(\log N)$. Resolving the labels costs $O(\log N)$, so $\log d_e=E_e/(4G)+O(\log(1/G))$ gives \Eqref{eq:connected-cuff} and \Eqref{eq:two-result}. For $E_0=4G\,EW_c$, the incoming mean squared deviation is $O(G)$. Thus $|\langle E\mid\Delta>0\rangle_\psi-E_0|\le\sqrt{\langle(E-E_0)^2\rangle_\psi/p_c}=O(\sqrt G)$ by Cauchy--Schwarz for $p_c$ bounded away from zero.

\section{A cross-section and the competing extremal surface}
\label{app:competing-cut}
\begin{figure}[!htb]
\centering
\begin{tikzpicture}[font=\footnotesize,line cap=round,line join=round,
  own/.style={MidnightBlue,line width=1pt},
  other/.style={black!70,line width=.9pt,densely dashed},
  ewline/.style={BrickRed,line width=1.4pt}]
  \begin{scope}[x=1.27cm,y=1.27cm]
    \draw[black!70,-{Stealth[length=3pt]}] (-.13,0) -- (3.18,0);
    \draw[other] (1,0) arc[start angle=0,end angle=180,radius=.5];
    \draw[other] (3,0) arc[start angle=0,end angle=180,radius=.8];
    \draw[own] (3,0) arc[start angle=0,end angle=180,radius=1.5];
    \draw[own] (1.4,0) arc[start angle=0,end angle=180,radius=.2];
    \pgfmathsetmacro{\pcoord}{3/7}
    \pgfmathsetmacro{\ewradius}{18/35}
    \draw[ewline] (\pcoord,0) arc[start angle=0,end angle={acos(12/37)},radius=\ewradius]
      coordinate (ewfoot);
    \fill[BrickRed] (ewfoot) circle[radius=.8pt];
    \node[BrickRed,inner sep=1pt] at (.53,.71) {$\Gamma_W$};
    \foreach \pos/\lab in {0/0,\pcoord/p,1/1,1.4/r,3/3}{
      \fill (\pos,0) circle[radius=.75pt];
      \node[below,inner sep=2pt] at (\pos,0) {$\lab$};
    }
  \end{scope}
\end{tikzpicture}
\caption{The cross-section $\Gamma_W$ ends on the surface of area $A_1$ (solid) and crosses the surface of area $A_2$ (dashed).}
\label{fig:competing-cut}
\end{figure}
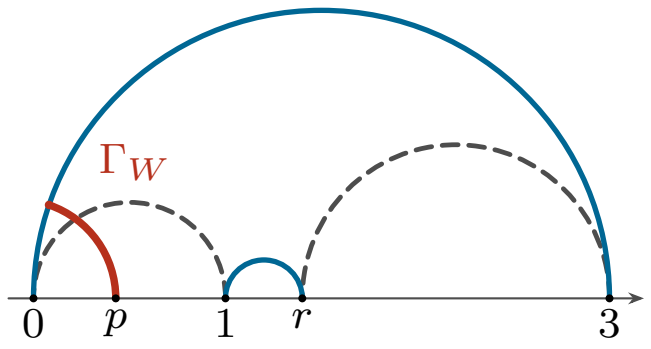

In the AdS$_3$ vacuum take $A\cup B=[0,1]\cup[r,3]$, $1<r<3/2$, with $A=[0,p]$, $B=[p,1]\cup[r,3]$ and $p$ small and positive (\figref{fig:competing-cut}). Both cross-sections are nonzero because the alternative wedge still connects $A$ to part of $B$. Write $A_{ij}$ for a regulated geodesic area. The extremal surfaces with areas $A_1=A_{03}+A_{1r}$ and $A_2=A_{01}+A_{r3}$ exchange dominance at $r=3/2$.

At the transition the cross-sections end on the $03$ and $01$ geodesics. With a common cutoff, in AdS units,
\[
 4G(EW_<^{\rm cl}-EW_>^{\rm cl})
 =\log\frac{3-p}{3(1-p)}>0.
\]
Time reflection makes the area bracket vanish at $t=0$. For $p=(x,t)$, write $A_W=\operatorname{Area}(\Gamma_W)$. Using $2A_W=A_{0p}+A_{p3}-A_{03}+\mathrm{const}$ gives $\{A_W,A_2\}\propto t/[(3-x)^2-t^2]\ne0$ for a small tilt~\cite[Eqs.~(4.35)--(4.38)]{KaplanMarolf2022}. Thus the area operators of the cross-section and the competing extremal surface need not commute.

\end{document}